\documentclass[submission,copyright,creativecommons]{eptcs}
\providecommand{\event}{Express/SOS 2026} 

\usepackage{iftex}

\ifpdf
  \usepackage{underscore}         
  \usepackage[T1]{fontenc}        
\else
  \usepackage{breakurl}           
\fi

\title{The Theory of Sequential Value Passing}
\author{Eduardo Costa Martins
\institute{Eindhoven University of Technology\\Eindhoven, The Netherlands}
}
\def\titlerunning{Sequential Value Passing}
\def\authorrunning{E. Costa Martins}

\usepackage{amsmath}
\usepackage{amssymb}
\usepackage{amsthm}
\usepackage{thmtools}
\usepackage{extra}
\usepackage{bm}
\usepackage{proof}
\usepackage{bbm}
\usepackage{float}
\usepackage{verbatim}
\usepackage{booktabs}
\usepackage{stmaryrd}
\usepackage{cleveref}

\DeclareSymbolFont{cmletters}{OML}{cmm}{m}{it}
\DeclareMathSymbol{\epsilon}{\mathord}{cmletters}{15}

\hypersetup{hidelinks}

\begin{document}
\maketitle

\begin{abstract}
Recently, sequential value passing was used to prove a process-theoretic generalisation of the classical theorem of the correspondence of pushdown automata and context-free grammars. We correct the proof, further simplify the sequential value passing process algebra used, and provide a sound and ground-complete axiomatisation of this process algebra.
\end{abstract}

\section{Introduction}

Classical automata theory is taught in virtually every computer science curriculum, with students being taught models of computation such as the nondeterministic finite automaton, the pushdown automaton, and the Turing machine. They model machines that carry out batch processes, as opposed to the systems of today that are able to communicate with the environment and other processes. Process theory enables one to reason about communicating processes, and thus began a series of works to view classical automata theory under a process-theoretic lens, starting with the notion of regular expressions~\cite{DBLP:journals/jacm/BaetenCG07}. This paper is concerned with the process-theoretic version of the correspondence between context-free grammars and pushdown automata.

Context-free grammars are interpreted as recursive process specifications over the process algebra $\TSP$ (Theory of Sequential Processes) which has action prefixing, sequential composition, choice, and successful and unsuccessful termination~\cite{baeten-context-free-2008}. The classical correspondence between context-free grammars and pushdown automata can then be considered in bisimulation semantics. It is found that recursive $\TSP$ processes and pushdown automata have incomparable expressive power in bisimulation semantics; there are recursive $\TSP$ processes that are not bisimilar to any pushdown automaton~\cite{baeten-process-theoretic-2010}, and likewise there are pushdown automata that are not bisimilar to any recursive $\TSP$ process~\cite{caucal-transition-1991,baeten-process-theoretic-2010}. To recover a correspondence, two changes need to be made to $\TSP$. Firstly, the theory $\TSPs$ is obtained by replacing sequential composition (denoted by $\_\cdot\_$ in $\TSP$) with sequencing, denoted by $\_;\_$. The difference between the two is that sequencing uses a stricter notion of termination. As a result, every $\TSPs$ process is bisimilar to some pushdown automaton~\cite{baeten-sequential-2017}. The second step is to extend $\TSPs$ with a notion of state awareness by means of data in the form of `attributes', and a data transferring mechanism known as `sequential value passing'.

The first variant of sequential value passing~\cite{baeten-pushdown-2023} uses a two-sorted syntax for describing processes. Determining the data state of a process required reasoning over propositional logic and defining an `effect function' over actions. Moreover, the correspondence proof itself required an additional assumption about this effect function. The second variant~\cite{baeten-sequential-2024} is a simplification that does away with these complexities. Unexpectedly, this variant lacked certain useful properties, such as the associativity of sequencing~\cite{costa-martins-axiomatising-2025}. Moreover, it uses almost twice as many operational rules compared to the first variant. 

This paper introduces a third variant, $\TSPac$, the Theory of Sequential Value Passing, together with a sound and ground-complete axiomatisation. $\TSPac$ combines the beneficial aspects of both of the previous theories whilst using fewer operational rules. The correspondence theorem for the previous variants of sequential value passing was phrased in terms of strong bisimilarity. It turns out the need for internal actions was overlooked. We fix the constructions used and re-establish the correspondence theorem in terms of branching bisimilarity, showing that each recursive $\TSPac$ process is branching bisimilar to a pushdown automaton, and each pushdown automaton is branching bisimilar to a recursive $\TSPac$ process.\smallskip

\noindent\textit{Outline.} In \Cref{sec:prelim}, we introduce the notions necessary to formalise a process-theoretic version of the classical correspondence between context-free grammars and pushdown automata, including the process algebra $\TSPs$. In \Cref{sec:tsvp}, we extend $\TSPs$ with sequential value passing. In \Cref{sec:equational} we provide a sound and ground-complete axiomatisation of $\TSPac$. In \Cref{sec:correspondence} we repair (in both directions) the correspondence proof, and provide an informal argument for why a strong bisimilarity correspondence is not possible using classical techniques. Lastly, we conclude in \Cref{sec:conclusion} and discuss future work.\smallskip

\noindent\textit{Acknowledgements.} Thanks to Bas Luttik and Jos Baeten for the correspondence about sequential value passing~\cite{baeten-pushdown-2023,baeten-sequential-2024} and suggestions for re-establishing the correspondence theorem.

\section{Preliminaries}\label{sec:prelim}

We use a \emph{labelled transition system} as a common semantic framework.

\begin{definition}
    A \emph{transition system space} is a 4-tuple $\langle S, \act, \rightarrow, \accept{}\rangle$ with:
	\begin{itemize}
		\item $S$ a set of states; 
		\item $\act$ is a set of actions of which $\tau\in\act$ is the invisible action; 
		\item ${\rightarrow}\subseteq S\times\act\times S$ is an $\act$-labelled \emph{transition relation}; and 
		\item ${\accept{}}\subseteq S$ is the set of \emph{final} or \emph{accepting} states.
	\end{itemize}    
    A \emph{labelled transition system} (LTS) is a 5-tuple $\langle S, \act, \rightarrow, \accept{}, \uparrow\rangle$ where $\langle S, \act, \rightarrow, \accept{}\rangle$ is a transition system space and ${\uparrow}\in S$ is a designated \emph{root} or \emph{initial} state.
\end{definition}

The transition relation is written infix and acceptance is written postfix, i.e. we write $p\xrightarrow{a}q$ and $p\accept{}$ for $(p,a,q)\in{\rightarrow}$ and $p\in{\accept{}}$, respectively. Additionally, we write $p\xrightarrow{a}$ iff there exists some $q\in S$ such that $p\xrightarrow{a}q$, and $p\rightarrow$ iff there exists some $a\in\act$ such that $p\xrightarrow{a}$. Lastly, we write $p\nxrightarrow{a}$, $p\nrightarrow$, and $p\naccept{}$ for the negation of $p\xrightarrow{a}$, $p\rightarrow$, and $p\accept{}$, respectively.

An equivalence defined on states of an LTS is extended to LTSs in the usual way: LTSs $L$ and $L'$ are equivalent iff in the disjoint union of $L$ and $L'$, their initial states are equivalent. Whereas the classical correspondence between context-free grammars and pushdown automata uses language equivalence, the de facto standard equivalence in process theory is (strong) bisimilarity.

\begin{definition}
    A symmetric binary relation $\RR$ on $S$ is a \emph{bisimulation} iff for all $p\RR q$ and $a\in\act$:
    \begin{enumerate}
        \item if $p\xrightarrow{a}p'$ for some $p'\in S$, then there exists $q'\in S$ such that $q\xrightarrow{a}q'$ and $p'\RR q'$; and
        \item if $p\accept{}$ then $q\accept{}$.
    \end{enumerate}
    We say that $p$ is \emph{bisimilar} to $q$, or $p\bisim q$, if and only if there exists a bisimulation, $\RR$, such that $p\RR q$.    
\end{definition}

We use the acceptance by final state notion of a pushdown automaton rather than the acceptance by empty stack notion. Classically, these interpretations are equally expressive, but in our context the final state interpretation is more expressive~\cite{baeten-process-theoretic-2010}.

\begin{definition}
    A \emph{pushdown automaton} (PDA) $M=\langle S, \act, \DD_M, \rightarrow, \uparrow, \accept{}\rangle$ is a sextuple with:
	\begin{itemize}
		\item $S$ is a finite set of states; 
		\item $\act$ is a set of actions of which $\tau\in\act$ is the invisible action; 
		\item $\DD_M$ is a finite data alphabet; 
		\item ${\rightarrow}\subseteq S\times\act\times(\DD_M\cup\Set{\epsilon})\times\DD_M^*\times S$ is a finite transition relation; 
		\item ${\uparrow}\in S$ is the initial state; and
		\item ${\accept{}}\subseteq S$ is the set of final or accepting states.
	\end{itemize}  
\end{definition}

We write $p\xrightarrow{a[\delta/x]}q$ if $(p,a,\delta,x,q)\in{\rightarrow}$. If $\delta\neq\epsilon$, then this has the meaning `$p$ can pop $\delta$, consume input symbol $a$, and push $x$ to transition to $q$'. If $\delta=\epsilon$, then the meaning is `if the stack is empty, then $p$ can consume input symbol $a$, and push $x$ to transition to $q$'. We associate an LTS with a PDA by considering the underlying transition relation that defines its language.

\begin{definition}\label{def:pdp}
    Let $M=\langle S, \act, \DD_M, \rightarrow, \uparrow, \accept{}\rangle$ be a pushdown automaton. The LTS associated with $M$ is $\LL(M)=\langle S_{\LL(M)}, \act, {\rightarrow_{\LL(M)}}, \accept{}_{\LL(M)}, \uparrow_{\LL(M)}\rangle$ defined as follows:
    \begin{enumerate}
        \item $S_{\LL(M)}=\Set{(s,x)\given s\in S\land x\in\DD_M^*}$;
        \item ${\rightarrow_{\LL(M)}}\subseteq S_{\LL(M)}\times \act\times S_{\LL(M)}$ is the least relation such that for all $s,s'\in S$, $a\in\act$, $d\in\DD_M$, and $x,x'\in\DD_M^*$ we have
        \begin{itemize}
            \item $(s,dx)\xrightarrow{a}_{\LL(M)}(t,x'x)$ if, and only if, $s\xrightarrow{a[d/x']}t$;
            \item $(s,\epsilon)\xrightarrow{a}_{\LL(M)}(t,x)$ if, and only if, $s\xrightarrow{a[\epsilon/x]}t$;
        \end{itemize}
        \item $\accept{}_{\LL(M)}=\Set{(s,x)\given{s\in\accept{}}\land x\in\DD_M^*}$; and
        \item $\uparrow_{\LL(M)}=(\uparrow,\epsilon)$.
    \end{enumerate}
    An LTS associated with a pushdown automaton is called a \emph{pushdown process} (PDP).
\end{definition}

We now present the process algebra $\TSPs$~\cite{baeten-sequential-2017}, which we extend in the next section. $\TSPs$ has the parameter $\act$, the set of possible actions, and the parameter $\PP$, a \emph{finite} set of \emph{process identifiers}. The set of $\TSPs$ expressions is generated by the following grammar ($a\in\act, X\in\PP$):
\[
    p \Coloneqq \bm{0}\;|\;\bm{1}\;|\;a.p\;|\;p+p\;|\;p;p\;|\;X
\]
A recursive specification is a mapping $\Delta$ from $\PP$ to the set of process expressions. We typically think of $\Delta$ as a set of defining equations, writing $X\overeq{def}p$ rather than $\Delta(X)=p$.

To reduce the number of parentheses when writing $\TSPs$ expressions we use the rule that action prefix ($a.p$) binds strongest, and alternative composition ($p+p$) binds weakest. For example, $a.\bm{1}+b.\bm{0}$ represents $(a.\bm{1})+(b.\bm{0})$, and not $a.(\bm{1}+b.\bm{0})$.

The semantics of $\TSPs$ is defined by means of structural operational semantics using a unary acceptance predicate $\accept{}$ (written postfix) and, for each $a\in\act$, a binary transition relation $\xrightarrow{a}$ (written infix). The operational rules of the transition system specification in \Cref{tab:sos-tsps} should be read as follows: if the predicates above the line are derivable for a given substitution, then the conclusion(s) below the line are derivable for the same substitution. The negative premise, $x\nrightarrow$, holds iff there is no $a\in\act$ and $\TSPs$ expression $x'$ for which $x\xrightarrow{a}x'$ is derivable. The operational rule AC1 is formally speaking, two separate operational rules with the same premise and different conclusions, and likewise for AC2.

\begin{table}[htbp]
    \setlength{\tabcolsep}{12pt} 
    \renewcommand{\arraystretch}{2.5} 
    \centering
    \caption{Operational rules for $\TSPs$.}
    \begin{tabular}{|c c|}
        \hline\rule{0pt}{2.5em}
        $\infer[\mathrm{T1}]{\bm{1}\accept{}}{}$ &
        $\infer[\mathrm{AP1}]{a.x\xrightarrow{a}x}{}$ \\
        $\infer[\mathrm{AC1}]{x+y\xrightarrow{a}x'\qquad y+x\xrightarrow{a}x'}{
            x\xrightarrow{a}x'
        }$ &
        $\infer[\mathrm{AC2}]{x+y\accept{}\qquad y+x\accept{}}{
            x\accept{}
        }$\\
        \multicolumn{2}{|c|}{
        \begin{tabular}{c c c}
            $\infer[\mathrm{S1}]{x;y\xrightarrow{a}x';y}{x\xrightarrow{a}x'}$ &
            $\infer[\mathrm{S2}]{x;y\xrightarrow{a}y'}{x\accept{} & x\nrightarrow & y\xrightarrow{a}y'}$ & 
            $\infer[\mathrm{S3}]{x;y\accept{}}{x\accept{} & y\accept{}}$
        \end{tabular}
        }\\
        $\infer[\mathrm{REC1}]{X\xrightarrow{a}x'}{
        x\xrightarrow{a}x'&X\overeq{def}x
        }$&
        $\infer[\mathrm{REC2}]{X\accept{}}{
        x\accept{}&X\overeq{def}x
        }$\\
        \hline
    \end{tabular}
    \label{tab:sos-tsps}
\end{table}

The transition system specification associates a transition system space with $\TSPs$ by defining the set of states as all $\TSPs$ process expressions, and the transitions and accepting states being those that are derivable using the operational rules. The LTS associated with a $\TSPs$ process expression $p$ is the fragment of the $\TSPs$ transition system space reachable from $p$, with $p$ designated as the root state.

The $\_;\_$ symbol represents sequencing. For $p=p_1;p_2;\dots;p_n$ (sequencing is associative) we call $p_1$ the \emph{head} of $p$ and $p_2;\dots;p_n$ the \emph{tail} of $p$. The semantics of sequencing are like that of the sequential composition in $\TSP$, with the exception that the semantics for sequential composition do not require the $x\nrightarrow$ premise in the rule S2. For this reason, it is useful to make the distinction between a terminating process and an accepting process. Whereas the notion of `terminating' is typically synonymous with `accepting,' we now say that a process is \emph{terminating} iff it is accepting \emph{and} cannot execute any actions.

It is well-known that the existence of negative premises such as $x\nrightarrow$ in a transition system specification means the transition system specification may not define a unique transition relation that agrees with provability. Fortunately, $\TSPs$ is stratifiable, and as a consequence, this is not the case~\cite{belder-sequencing-2019}. The extended theory, $\TSPac$, that we introduce in the next section is also stratifiable~\cite{costa-martins-axiomatising-2025}. Further details about stratifiability are beyond the scope of this paper. As usual, we must restrict our scope to \emph{guarded} recursive specifications: a process expression is guarded if each occurrence of a process identifier is within the scope of an action prefix, and a recursive specification is guarded if each defining equation is guarded. For the remainder of this paper, we use the term \emph{action-guarded} instead of guarded, so as to avoid confusion with another kind of guardedness introduced in the next section.

\section{Theory of Sequential Value Passing}\label{sec:tsvp}

We now obtain $\TSPac$, the Theory of Sequential Value Passing, by extending $\TSPs$ with a notion of data. Alongside $\PP$ and $\act$, there is a third parameter, $\DD$, a finite data set. The syntax of $\TSPac$ is generated by the following grammar ($a\in\act, X\in\PP, d\in\DD, \delta\in\DD\cup\Set{\ominus}$):
\[
    p \Coloneqq \bm{0}\;|\;\bm{1}\;|\;a.p\;|\;p+p\;|\;p;p\;|\;X\;|\;d\rse p\;|\;\delta\guard p
\]
The elements of $\DD$ are called \emph{attributes}. We use $\ominus$ to represent the absence of an attribute, and write $\DD_\ominus$ to denote $\DD\cup\Set{\ominus}$. A process can be assigned an attribute value using the \emph{attribute assignment operator}, $d\rse\_$. Using the \emph{guarded command} operator, $\delta\guard\_$, a process can be given conditional behaviour that depends on its assigned attribute. For example, the process $p=d\guard a.\bm{1}$ is absent of any attribute assignment, so it has no attribute value. Since $a.\bm{1}$ is guarded by $d$ in $p$, the behaviour associated with $a.\bm{1}$ cannot be executed. The process $q=d\rse p$ now has attribute value $d$, so the behaviour associated with $a.\bm{1}$ is enabled, namely $q$ has an $a$-transition to the terminating state $\bm{1}$. Note that $\bm{1}$ has no attribute assigned to it---attributes are not carried over by transitions. We also allow $\ominus$ as a guard, in order to describe behaviour that is only possible in the absence of an attribute. For example, $p'=\ominus\guard a.\bm{1}$ admits an $a$-transition, but $d\rse p'$ does not.

The operational rules for $\TSPac$ use an auxiliary consistency predicate $\cons\delta$ with $\delta\in\DD_\ominus$, where $p\cons\delta$ has the meaning `$p$ has attribute $\delta$' if $\delta\in\DD$ or `$p$ has no attribute' if $\delta=\ominus$. We wish to reduce our scope to processes which have at most one attribute assigned to them, so-called consistent processes. This is enforced in the operational semantics using the $\cons\delta$ predicate as follows: 
\begin{enumerate}
    \item We say $p$ is \emph{consistent}, and write $p\cons$, iff there exists some $\delta\in\DD_\ominus$ such that $p\cons\delta$.
    \item The operational rules for $\cons\delta$ are such that a consistent process has exactly one attribute, see \Cref{prop:one-cons}.
    \item The operational rules for $\TSPac$ processes require that the transition sources and targets are consistent, see \Cref{prop:cond-cons}.
\end{enumerate}
The operational rules for consistency are given in \Cref{tab:sos-cons}. The variables $\delta$ and $\gamma$ in these operational rules are existentially quantified, either over some specified domain, or otherwise over $\DD_\ominus$. The operational rule S0 for the consistency of a sequencing $p;q$ requires that the right-hand side argument of the sequencing does not have an attribute value. This way, if $p;q$ is consistent and $p$ can reach some state $p'$, then also $p';q$ is consistent. As a consequence, we use fewer operational rules for consistency compared to previous variants of $\TSPac$.

\begin{table}[htbp]
    \setlength{\tabcolsep}{15pt} 
    \renewcommand{\arraystretch}{2.5} 
    \centering
    \caption{Operational rules for consistency.}
    \begin{tabular}{|c c|}
        \hline\rule{0pt}{3em}
        $\infer[\mathrm{Z0}]{\bm{0}\cons\ominus}{}$ & 
        $\infer[\mathrm{T0}]{\bm{1}\cons\ominus}{}$ \\
        $\infer[\mathrm{AP0}]{a.x\cons\ominus}{}$ & 
        $\infer[\mathrm{AC0}]{x+y\cons\delta\qquad y+x\cons\delta}{
        x\cons\gamma&y\cons\delta&\gamma\in\Set{\ominus,\delta}}$ \\
        $\infer[\mathrm{S0}]{x;y\cons\delta}{x\cons\delta & y\cons\ominus}$ &
        $\infer[\mathrm{REC0}]{X\cons\delta}{x\cons\delta & X\overeq{def}x}$\\
        $\infer[\mathrm{AA0}]{d\rse x\cons d}{x\cons\delta & \delta\in\Set{\ominus,d}}$ & 
        $\infer[\mathrm{G0}]{\delta\guard x\cons\ominus}{x\cons\gamma & \gamma\in\Set{\ominus,\delta}}$
        \\[0.5em]
        \hline
    \end{tabular}
    \label{tab:sos-cons}
\end{table}

The operational rules for $\TSPac$ use two auxiliary relations $\xrightarrow{\delta,a}$ and $\accept{\delta}$, describing conditional transitions and acceptance guarded by $\delta$. The interplay between conditional behaviour and attributes is given by the two operational rules in \Cref{tab:sos-observe}. The rules have the meaning `if some conditional behaviour of $x$ is guarded by $\delta$, and $x$ has attribute value $\delta$, then the conditional behaviour is enabled'.

\begin{table}[htbp]
    \setlength{\tabcolsep}{15pt} 
    \renewcommand{\arraystretch}{2} 
    \centering
    \caption{Operational rules for concrete behaviour.}
    \begin{tabular}{|c c|}
        \hline\rule{0pt}{4em}
        $\infer[\mathrm{O1}]{x\xrightarrow{a}x'}{x\xrightarrow{\delta,a}x' & x\cons\delta}$ &
        $\infer[\mathrm{O2}]{x\accept{}}{x\accept{\delta} & x\cons\delta}$\\[0.5em]
        \hline
    \end{tabular}
    \label{tab:sos-observe}
\end{table}

The rules in \Cref{tab:sos-observe} are the only ones that derive the \emph{concrete behaviour} $\accept{}$ and $\xrightarrow{a}$ which defines the $\TSPac$ transition system space. The rules in \Cref{tab:sos-tsps} for $\TSPs$ do not apply to $\TSPac$, and instead we introduce, for each rule in $\TSPs$, a conditional variant for $\TSPac$ in \Cref{tab:sos-tsps-cond}: each $\xrightarrow{a}, \accept{}, \nrightarrow$ is replaced by $\xrightarrow{\delta,a}, \accept{\delta}, \nxrightarrow{\delta,}$, where $x\nxrightarrow{\delta,}$ holds iff there is no $a,x'$ for which $x\xrightarrow{\delta,a}x'$ is derivable. Moreover, each rule is given additional consistency premises of the form $x\cons$, which is shorthand for an $x\cons\gamma$ premise with $\gamma$ fresh and existentially quantified. Together with similar rules for attribute assignment and guarded command in \Cref{tab:sos-attr-guard}, these are all the rules of $\TSPac$. The following propositions verify that consistency has the properties we expect.

\begin{table}[htbp]
    \setlength{\tabcolsep}{12pt} 
    \renewcommand{\arraystretch}{2.5} 
    \centering
    \caption{Conditional semantics of $\TSPs$ operators.}
    \begin{tabular}{|c c c|}
        \hline
        \multicolumn{3}{|c|}{
        \begin{tabular}{c c}
            \rule{0pt}{4em}
            $\infer[\mathrm{T1}]{\bm{1}\accept{\delta}}{\bm{1}\cons}$ &
            $\infer[\mathrm{AP1}]{a.x\xrightarrow{\delta,a}x}{a.x\cons & x\cons}$\\
            $\infer[\mathrm{AC1}]{x+y\xrightarrow{\delta,a}x'\qquad y+x\xrightarrow{\delta, a}x'}{
            x\xrightarrow{\delta,a}x' & x+y\cons
            }$ &
            $\infer[\mathrm{AC2}]{x+y\accept{\delta}\qquad y+x\accept{\delta}}{
                x\accept{\delta} & x+y\cons
            }$
        \end{tabular}
        }\\[3em]
        $\infer[\mathrm{S1}]{x;y\xrightarrow{\delta,a}x';y}{x\xrightarrow{\delta,a}x' & x;y\cons}$ &
        $\infer[\mathrm{S2}]{x;y\xrightarrow{\delta,a}y'}{x\accept{\delta} & x\nxrightarrow{\delta,} & y\xrightarrow{\delta, a}y' & x;y\cons}$ & 
        $\infer[\mathrm{S3}]{x;y\accept{\delta}}{x\accept{\delta} & y\accept{\delta} & x;y\cons}$\\
        \multicolumn{3}{|c|}{
        \begin{tabular}{c c}
            $\infer[\mathrm{REC1}]{X\xrightarrow{\delta,a}x'}{
            x\xrightarrow{\delta,a}x'&X\overeq{def}x & X\cons
            }$&
            $\infer[\mathrm{REC2}]{X\accept{\delta}}{
            x\accept{\delta}&X\overeq{def}x&X\cons
            }$
        \end{tabular}
        }\\[1em]
        \hline
    \end{tabular}
    \label{tab:sos-tsps-cond}
\end{table}

\begin{table}[htbp]
    \setlength{\tabcolsep}{15pt} 
    \renewcommand{\arraystretch}{3} 
    \centering
    \caption{Conditional semantics of attribute assignment and guarded command.}
    \begin{tabular}{|c c|}
        \hline\rule{0pt}{4em}
        $\infer[\mathrm{AA1}]{d\rse x\xrightarrow{d,a}x'}{x\xrightarrow{d,a}x' & d\rse x\cons}$ &
        $\infer[\mathrm{G1}]{\delta\guard x\xrightarrow{\delta,a}x'}{x\xrightarrow{\delta,a}x' & \delta\guard x\cons}$\\
        $\infer[\mathrm{AA2}]{d\rse x\accept{d}}{x\accept{d} & d\rse x\cons}$ &
        $\infer[\mathrm{G2}]{\delta\guard x\accept{\delta}}{x\accept{\delta} & \delta\guard x\cons}$\\
        \hline
    \end{tabular}
    \label{tab:sos-attr-guard}
\end{table}

\begin{restatable}{proposition}{onecons}\label{prop:one-cons}
    Let $p$ be a consistent $\TSPac$ process. There exists exactly one $\delta\in\DD_\ominus$ such that $p\cons\delta$.    
\end{restatable}

\begin{restatable}{proposition}{condcons}\label{prop:cond-cons}
    Let $p$ and $q$ be process expressions. If for some $\delta\in\DD_\ominus$, and $a\in\mathcal{A}$ it holds that $p\xrightarrow{\delta,a}q$, $p\accept{\delta}$, or $q\xrightarrow{\delta,a}p$, then $p\cons$.
\end{restatable}

\Cref{prop:cond-cons} is the reason why we only require consistency of the transition sources in all operational rules except AP1. Some operational rules can be simplified further. For example, the $\bm{1}\cons$ and $a.x\cons$ premises in operational rules T1 and AP1 are superfluous due to the operational rules T0 and AP0, and the $x;y\cons$ premise in rules S1--S3 can be reduced to $y\cons\ominus$ by \Cref{prop:cond-cons}. We chose not to do so, in order to keep the presentation of operational rules uniform.

We use the following shorthand, writing $p\xrightarrow{\delta,a}$ iff there exists some $\TSPac$ expression $q$ such that $p\xrightarrow{\delta, a}q$, and $p\xrightarrow{\delta,}$ iff there exists some $a\in\act$ such that $p\xrightarrow{\delta,a}$. We write $p\nxrightarrow{\delta,a}$, $p\nxrightarrow{\delta,}$, and $p\naccept{\delta}$ for the negation of $p\xrightarrow{\delta, a}$, $p\xrightarrow{\delta,}$, and $p\accept{\delta}$, respectively. Lastly, $\ominus\rse p$ denotes $p$.

\begin{example}\label{example:coin-toss-two}
    We illustrate the notion of `sequential value passing' with a coin toss game that is won if the result of the coin toss is heads. Consider the following process expressions:
    \begin{align*}
        \mathrm{Toss} &= \mathrm{toss}.h\rse\bm{1} + \mathrm{toss}.t\rse\bm{1}\\
        \mathrm{Result} &= h\guard\mathrm{win}.\bm{1} + t\guard\mathrm{lose}.\bm{0}
    \end{align*}
    The transition system associated with the process $\mathrm{Toss;Result}$ is shown in \Cref{fig:coin-toss-two}. For illustrative purposes, the states are annotated with the attribute value of the underlying expression. We emphasise that the attribute values are not part of the LTS structure.
    
    It is quite straightforward to prove that $\mathrm{Toss;Result}\xrightarrow{\mathrm{toss}}(h\rse\bm{1});\mathrm{Result}$. Then, $h\rse\bm{1}\accept{h}$ and $h\rse\bm{1}\nxrightarrow{h,}$. Since $h\rse\bm{1}\cons h$, it holds that $h\rse\bm{1}$ is terminating by O1 and O2, and moreover $(h\rse\bm{1});\mathrm{Result}\cons h$ by S0. Therefore, S2 and O1 derive $(h\rse\bm{1});\mathrm{Result}\xrightarrow{\mathrm{win}}\bm{1}$. Essentially, the attribute value of a terminating head is passed to the tail of the sequencing. As a result, $(h\rse\bm{1});\mathrm{Result}$ behaves the same as $h\rse\mathrm{Result}$. This property is known as `sequential value passing'.
    
    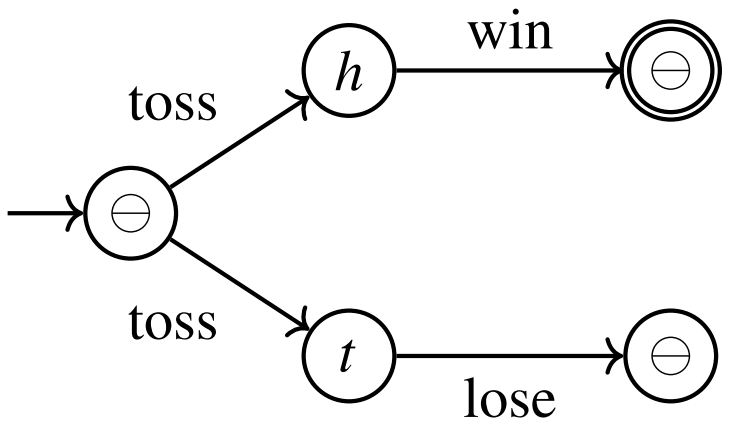
\begin{figure}[H]
        \centering
        \begin{tikzpicture}
            \node[node] (p) {$\ominus$};
            \node[node] (q) [above right=0.5cm and 1cm of p] {$h$};
            \node[node] (r) [below right=0.5cm and 1cm of p] {$t$};
            \node[finalnode] (qp) [right=of q] {$\ominus$};
            \node[node] (rp) [right=of r] {$\ominus$};
            \coordinate[left=0.5cm of p] (init);

            \draw[->] (p) to["toss"] (q);
            \draw[->] (p) to["toss" below left] (r);
            \draw[->] (init) to (p);
            \draw[->] (q) to["win"] (qp);
            \draw[->] (r) to["lose" below] (rp);
        \end{tikzpicture}
        \caption{Coin toss game won after tossing a heads. A double circle such as the one after the `win' transition denotes an accepting state.}
        \label{fig:coin-toss-two}
    \end{figure}
\end{example}

\begin{proposition}
    Bisimilarity is not a congruence for $\TSPac$.
\end{proposition}
\begin{proof}
    Consider the process Result from the previous example. Note that $(h\rse\bm{1});\mathrm{Result}\xrightarrow{\mathrm{win}}$, whereas $(t\rse\bm{1});\mathrm{Result}\nxrightarrow{\mathrm{win}}$. Hence, the two processes are not bisimilar, even though $h\rse\bm{1}\bisim t\rse\bm{1}$.
\end{proof}

Bisimilarity is not a congruence for $\TSPac$ because it does not capture the change in behaviour resulting from the assignment of attributes. This is common for process algebras with a notion of data, so there are a number of equivalences in the literature used to remedy this~\cite{mousavi-congruence-2004}. We find that the notion of \emph{stateless bisimilarity} serves as a congruence for $\TSPac$, however we must adapt the common definition as it is for process algebras with a two-sorted syntax such as the first variant of $\TSPac$~\cite{baeten-pushdown-2023}.

\begin{definition}
    A symmetric binary relation $\mathcal{R}$ on $\TSPac$ terms is a \emph{stateless bisimulation} if for each $\delta\in\DD_\ominus, a\in\act$, and $\TSPac$ term $p'$, whenever $p\RR q$ then:
    \begin{enumerate}
        \item $p\cons\delta$ implies $q\cons\delta$;
        \item $p\xrightarrow{\delta,a}p'$ implies there exists a $\TSPac$ term $q'$ such that $q\xrightarrow{\delta,a}q'$ and $p'\mathcal{R}q'$; and
        \item $p\accept{\delta}$ implies $q\accept{\delta}$.
    \end{enumerate}
    We say that $p$ is \emph{stateless bisimilar} to $q$, or $p\bisim_{sl} q$, if and only if there exists a stateless bisimulation, $\mathcal{R}$, such that $p\mathcal{R}q$.
\end{definition}

\begin{restatable}{proposition}{cong}\label{prop:cong}
    Stateless bisimilarity is finer than bisimilarity, and it is a congruence for $\TSPac$. Moreover, $\bisim_{sl}$ is a stateless bisimulation.
\end{restatable}

The idea of using the operational rules in \Cref{tab:sos-observe} (and only those rules) to define the $\TSPac$ transition system space brings about many benefits compared to the previous variant of $\TSPac$~\cite{baeten-sequential-2024}. In short, it reduces the number of operational rules required, and it means we do not need to introduce any extra operational rules for the function symbols of $\TSPs$, i.e. the rules in \Cref{tab:sos-tsps} correspond one-to-one to the rules in \Cref{tab:sos-tsps-cond}. It also provides a clear workflow for deriving the concrete behaviour of a $\TSPac$ process: first determine its attribute value, and then the conditional behaviour w.r.t. that attribute. Lastly, it allows us to describe behaviour conditioned on the absence of an attribute, which is why sequencing is associative in $\TSPac$, but not in the previous variant. We illustrate this with the following example.

\begin{example}\label{eg:associativity}
    Consider the following process expressions, with $d\in\DD,\delta\in\DD_\ominus$:
    \begin{align*}
        p &= \delta\rse\bm{1}\\
        q &= \bm{1}+d\guard a.\bm{0}\\
        r &= b.\bm{0}\quad.
    \end{align*}
    We will consider the processes $p;(q;r)$ and $(p;q);r$. The latter can be understood as follows: the value $\delta$ is passed from $p$ to $q$, and therefore $p;q$ is terminating iff $\delta\neq d$. Thus, there is an $a$-transition (stemming from $q$) iff $\delta=d$ and a $b$-transition (stemming from $r$) otherwise.

    Now consider $p;(q;r)$. We have that $q;r\xrightarrow{b}$, and for $p;(q;r)$ to be bisimilar to $(p;q);r$, we want that this $q;r\xrightarrow{b}$ transition is propagated only when $\delta\neq d$. The solution in the current semantics is to disallow concrete transitions from being propagated, and to derive them only using operational rules O1 and O2. This means we must introduce $\ominus$ as a guard, to speak of the transitions that are propagated in the absence of an attribute. This way, we may reason that $q;r\xrightarrow{\gamma,b}$ for all $\gamma\in\DD_\ominus$ except $d$, and thus $p;(q;r)\xrightarrow{b}$ iff $\delta\neq d$.
    
    The previous semantics of $\TSPac$ relied on the propagation of concrete actions to describe behaviour in the absence of an attribute, since there was no auxiliary relation such as $\xrightarrow{\ominus,a}$. In this case, that meant the existence of the $p;(q;r)\xrightarrow{b}$ transition did not depend on the value of $\delta$, and thus it could not be bisimilar to $(p;q);r$, where there is a dependency on $\delta$.
\end{example}

\section{Equational Theory}\label{sec:equational}

We now consider the equational theory of the recursion-free fragment of $\TSPac$. Equational reasoning allows us to reason over $\TSPac$ expressions syntactically rather than semantically. We see the usefulness in the next section, where we use equational reasoning to establish the correspondence between $\TSPac$ processes and pushdown automata. The axiomatisation we provide is sound and ground-complete w.r.t. stateless bisimilarity. We have no need for $\omega$-completeness, and thus the variables $x,y,z,\dots$ used in expressing the axioms range over $\TSPac$ expressions and are not considered free variables.

\begin{definition}[Soundness and Ground-completeness]
    An equation $p=q$, where $p$ and $q$ are $\TSPac$ process expressions, is \emph{sound} iff $p\bisim_{sl}q$.

    A set $E$ of equations is \emph{ground-complete} iff for all $\TSPac$ process expressions $p,q$, if $p\bisim_{sl}q$ holds, then $p=q$ is derivable using the equations in $E$ and the rules of equational logic.
\end{definition}

Much like $\TSPs$, we find that $\TSPac$ is not finitely axiomatisable. For $\TSPs$, the addition of an auxiliary \emph{non-acceptance} operator to the syntax of $\TSPs$ was enough to obtain a finite axiomatisation~\cite{belder-sequencing-2019}. We reintroduce non-acceptance to $\TSPac$ with the operational rules shown in \Cref{tab:sos-na}, adapted slightly to account for the introduction of attributes and conditionals.

\begin{table}[htbp]
    \setlength{\tabcolsep}{15pt} 
    \renewcommand{\arraystretch}{2} 
    \centering
    \caption{Operational rules for non-acceptance in $\TSPac$.}
    \begin{tabular}{|c c|}
    \hline\rule{0pt}{4em}
    $\infer[\mathrm{NA0}]{NA(x)\cons\delta}{x\cons\delta}$&
    $\infer[\mathrm{NA1}]{NA(x)\xrightarrow{\delta,a}x'}{
        x\xrightarrow{\delta,a}x' & NA(x)\cons
    }$\\[0.5em]
    \hline
    \end{tabular}
    \label{tab:sos-na}
\end{table}

Intuitively, $NA(p)$ describes a process that behaves like $p$, except without (conditional) acceptance. Note that $NA(p)$ may transition into an accepting state, but $NA(p)$ itself is not accepting.

In order to finitely axiomatise $\TSPac$, we also introduce the \emph{consistency assertion} operator, $\ca{\delta}(\_)$ for each $\delta\in\DD_\ominus$. Intuitively, $\ca{\delta}(p)$ behaves as $p$ if $p\cons\delta$, and otherwise it behaves like the deadlock state with attribute $\delta$. The operational rules for consistency assertion are found in \Cref{tab:sos-ca}. We conjecture that this operator is necessary in order to finitely axiomatise $\TSPac$. We also use the constant $\bot$, with no operational rules, to express the inconsistent process. Note that by \Cref{prop:cond-cons}, all inconsistent processes are in the same stateless bisimilarity equivalence class. Therefore, $\bot$ is used out of convenience rather than necessity, as all instances of $\bot$ in an axiomatisation may be replaced by some other inconsistent process.

\begin{table}[H]
    \setlength{\tabcolsep}{15pt} 
    \renewcommand{\arraystretch}{2} 
    \centering
    \caption{Operational rules for consistency assertion in $\TSPac$.}
    \begin{tabular}{|c c c|}
    \hline\rule{0pt}{4em}
    $\infer[\mathrm{C0}]{\ca{\gamma}(x)\cons\gamma}{}$ &
    $\infer[\mathrm{C1}]{\ca{\gamma}(x)\xrightarrow{\delta,a}x'}{
        x\xrightarrow{\delta, a}x'&x\cons\gamma
    }$&
    $\infer[\mathrm{C2}]{\ca{\gamma}(x)\accept{\delta}}{
        x\accept{\delta} & x\cons\gamma
    }$\\[0.5em]
    \hline
    \end{tabular}
    \label{tab:sos-ca}
\end{table}

We now present a finite, sound and ground-complete axiomatisation of $\TSPac$. We use the following notation:
\begin{itemize}
    \item $\sum_{i=1}^0 x_i=\bm{0}$ and $\sum_{i=1}^{n+1}x_i=\sum_{i=1}^nx_i+x_{n+1}$.
    \item $\sum_{\delta\in\emptyset} x_\delta=\bm{0}$ and $\sum_{\delta\in\Set{\varepsilon}\cup\DD'}x_\delta=\sum_{\delta\in\DD'}x_\delta+x_{\varepsilon}$.
    \item $\DD'\guard x$ with $\DD'\subseteq\DD_\ominus$ denotes $\sum_{\delta\in\DD'}\delta\guard x$.
\end{itemize}
The order of summation is unimportant since alternative composition is commutative and associative.

First, consider the axioms in \Cref{tab:ax-tsps-gen}. These are generalisations of the axioms for $\TSPs$~\cite{belder-sequencing-2019}. The changes are as follows:
\begin{itemize}
    \item Axioms A7, A9 (which describes sequential value passing), and A10 now include an attribute assignment and an assertion that the tail has no attribute value. The assertion is necessary because $p;q$ may be inconsistent even though $p$ and $q$ themselves are both consistent. For example, Axiom A7 does not apply to the inconsistent process $p=\bm{0};(d\rse\bm{1})$, since the right-hand side of the axiom is necessarily consistent, but $p$ is inconsistent. The attribute assignment is used to generalise the original axioms, which may be recovered by taking $\delta=\ominus$. 
    \item Axiom A12 describes how acceptance in the head of a sequencing may distribute if the head of the sequencing can execute a transition. This is coded by the $a.\ca{\delta}(x)$ summand. In $\TSPs$, the consistency assertion is not needed, since $a.x\xrightarrow{a}x$ always holds, but now we require that $x$ is consistent. Axiom A12 was originally two separate axioms in~\cite{belder-sequencing-2019}, one where the tail has acceptance, and one where it does not. The two axioms collapse into one, since the latter may be expressed by taking $\DD'=\emptyset$.
\end{itemize}
We note that Axiom A4 is missing. This $\TSP$ axiom expressed the left-distributivity of sequential composition over alternative composition. It is not sound in $\TSPs$ (or $\TSPac$), where it is replaced by Axiom A11.

\begin{table}[htbp]
    \renewcommand{\arraystretch}{1.1} 
    \centering
    \caption{$\TSPac$ axioms that generalise $\TSPs$ axioms ($a\in\act,\delta\in\DD_\ominus, \DD'\subseteq\DD-\ominus$).}
    \begin{tabular}{|r @{${}={}$} l r r @{${}={}$} l r|}
        \hline\rule{0pt}{1.65em}
        $x+y$ & $y+x$ & A1 & 
        $(x+y)+z$ & $x+(y+z)$ & A2\\
        $x+x$ & $x$ & A3 & 
        $(x;y);z$ & $x;(y;z)$ & A5\\
        $x+\bm{0}$ & $x$ & A6 & 
        $(\delta\rse\bm{0});\ca{\ominus}(x)$ & $\delta\rse\bm{0}$ & A7\\
        $x;\bm{1}$ & $x$ & A8 &
        $(\delta\rse\bm{1});\ca{\ominus}(x)$ & $\delta\rse\ca{\ominus}(x)$ & A9\\
        $(\delta\rse a.x);\ca{\ominus}(y)$ & $\delta\rse a.(x;\ca{\ominus}(y))$ & A10 &
        $NA(x+y);z$ & $NA(x);z+NA(y);z$ & A11\\
        \multicolumn{5}{|c}{
        \begin{tabular}{r @{${}={}$} l}
            $(a.\cons_\delta(x)+y+\bm{1});(NA(z)+\DD'\guard\bm{1})$ & $(a.\cons_\delta(x)+y);(NA(z)+\DD'\guard\bm{1})+\DD'\guard\bm{1}$
        \end{tabular}
        } & A12\\[0.5em]
        \hline
    \end{tabular}
    \label{tab:ax-tsps-gen}
\end{table}

The axioms in \Cref{tab:ax-attr-guard} are for the newly added operators of $\TSPac$, the most notable of which are Axioms G5 and G7. Axiom G5 expresses that unconditional behaviour is the same as conditional behaviour that can be executed under any condition. Axiom G7 is similar to Axiom A11 in the sense that it is a special case of distributivity. It shows that conditional behaviour can be separated.

\begin{table}[htbp]
    \renewcommand{\arraystretch}{1.1} 
    \centering
    \caption{$\TSPac$ axioms for attribute assignment and guarded command ($d\in\DD,\delta\in\DD-\ominus$).}
    \begin{tabular}{|r @{${}={}$} l r r @{${}={}$} l r|}     
        \hline\rule{0pt}{1.65em}
        $\delta\guard\bm{0}$ & $\bm{0}$ & G1 &
        $\delta\guard(x+y)$ & $(\delta\guard x)+(\delta\guard y)$ & G2 \\
        $\delta\guard(\delta\guard x)$ & $\delta\guard x$ & G3 &
        $\delta\guard(\varepsilon\guard\ca{\ominus}(x))$ & $\bm{0}\qquad(\delta\neq\varepsilon)$ & G4\\
        $\DD_\ominus\guard\ca{\ominus}(x)$ & $\ca{\ominus}(x)$ & G5 &
        $\delta\guard(\delta\rse x)$ & $\delta\guard x$ & G6 \\
        \multicolumn{5}{|c}{
        \begin{tabular}{r @{${}={}$} l}
            $\bigl(\sum_{\gamma\in\DD_\ominus}\gamma\guard x_\gamma\bigr);y$ & $\sum_{\gamma\in\DD_\ominus}\gamma\guard(x_\gamma;y)$\\[1em]
            $\delta\rse(x+y)$ & $(\delta\rse x) + y$
        \end{tabular}
        } & 
        \begin{tabular}{r@{}}
            G7  \\[1em]
            S1
        \end{tabular}\\
        $d\rse(d\guard x)$ & $d\rse x$ & S2 & 
        $d\rse(\delta\guard\ca{\ominus}(x))$ & $d\rse\bm{0}\qquad(d\neq\delta)$ & S3\\[0.5em]
        \hline
    \end{tabular}
    \label{tab:ax-attr-guard}
\end{table}

\begin{restatable}{lemma}{intersection}\label{lem:intersection}
    Let $\DD',\DD''\subseteq\DD_\ominus$. The following equations are derivable using the axioms in \Cref{tab:ax-attr-guard}:
    \begin{align*}
        \DD'\guard x + \DD''\guard x &= \DD'\cup\DD''\guard x\\
        \DD'\guard(\DD''\guard\ca{\ominus}(x)) &= \DD'\cap\DD''\guard\ca{\ominus}(x)\quad.
    \end{align*}    
\end{restatable}

Lastly, the axioms in \Cref{tab:ax-aux} are the axioms for auxiliary operators. These can be used to determine if a process is non-accepting, the attribute value of a process, and the inconsistency of a process. 

To show that the set of axioms in \Cref{tab:ax-tsps-gen,tab:ax-attr-guard,tab:ax-aux} is ground-complete, we use a standard technique~\cite{finite-bases}. We establish a head normal form for $\TSPac$, a standard format for process expressions with reduced syntactic complexity. We show that each process expression is derivably equal to some process expression in head normal form, and then show that two stateless bisimilar processes in head normal form are syntactically equal up to some minor differences.

\begin{table}[H]
    \centering
    \caption{Axioms for auxiliary operators of $\TSPac$ ($a\in\act, d,e\in\DD,\delta,\varepsilon\in\DD-\ominus$).}
    \begin{tabular}{|r @{${}={}$} l r r @{${}={}$} l r|}
        \hline\rule{0pt}{1.65em}
        $NA(\bm{0})$ & $\bm{0}$ & NA1 & $NA(\bm{1})$ & $\bm{0}$ & NA2\\
        $NA(a.x)$ & $a.x$ & NA3 & $NA(x+y)$ & $NA(x)+NA(y)$ & NA4\\
        $NA(d\rse x)$ & $d\rse NA(x)$ & NA5 & $NA(d\guard x)$ & $d\guard NA(x)$ & NA6\\[1em]
        
        $\ca{\ominus}(\bm{0})$ & $\bm{0}$ & C1 & 
        $\ca{\ominus}(\bm{1})$ & $\bm{1}$ & C2\\
        $\ca{\ominus}(a.x)$ & $a.x$ & C3 & 
        $\ca{\ominus}(\ca{\ominus}(x)+\ca{\ominus}(y))$ & $\ca{\ominus}(x)+\ca{\ominus}(y)$ & C4\\
        $\ca{d}(d\rse\ca{\ominus}(x))$ & $d\rse\ca{\ominus}(x)$ & C5 &
        $\ca{\ominus}(\delta\guard\ca{\ominus}(x))$ & $\delta\guard\ca{\ominus}(x)$ & C6\\
        $\ca{\delta}(\ca{\delta}(x);\ca{\ominus}(y))$ & $\ca{\delta}(x);\ca{\ominus}(y)$ & C7 &
        $\ca{\delta}(\ca{\varepsilon}(x))$ & $\delta\rse\bm{0}\qquad(\delta\neq\varepsilon)$ & C8\\[1em]

        \multicolumn{6}{|c|}{        
        \begin{tabular}{r @{${}={}$} l r r @{${}={}$} l r r @{${}={}$} l r}
            $a.\bot$ & $\bm{0}$ & B1 &
            $x+\bot$ & $\bot$ & B2 &
            $d\rse\bot$ & $\bot$ & B3\\
            $d\rse(e\rse x)$ & $\bot\qquad(d\neq e)$ & B4 &
            $d\guard\bot$ & $\bot$ & B5 &
            $\bot;x$ & $\bot$ & B6\\
            $x;(d\rse y)$ & $\bot$ & B7 &
            $NA(\bot)$ & $\bot$ & B8 &
            $\ca{\delta}(\bot)$ & $\delta\rse\bm{0}$ & B9
        \end{tabular}
        }\\[1.5em]
        \hline
    \end{tabular}    
    \label{tab:ax-aux}
\end{table}

\begin{definition}[Head Normal Form]
    We say a $\TSPac$ process, $p$, is in \emph{Head Normal Form} (HNF) iff it is of the form:
    \begin{align*}
        p &= \bot\quad\text{or}\\
        p &= \gamma\rse\bigl(\sum_{\delta\in\DD}\delta\guard p_\delta\bigr)\qquad\text{with each }p_\delta\text{ of the form}\\
        p_\delta &= \sum_{i=1}^n a_i.\ca{\varepsilon_i}(p_i)\;[+\bm{1}]
    \end{align*}
    where $n\in\NN, a_i\in\act,\varepsilon_i,\gamma\in\DD_\ominus$, each $p_i$ is a $\TSPac$ process, and $[+\bm{1}]$ denoting an optional $\bm{1}$ summand. If $p\neq\bot$, then $\gamma$ is its \emph{attribute value}. The \emph{acceptance condition} of $p$ is the set $\mathbbm{1}[p]\subseteq\DD_\ominus$ containing $\delta\in\DD_\ominus$ iff $p_\delta$ has a $\bm{1}$ summand.
\end{definition}

The definition for head normal form contains some redundancy. If $p\neq\bot$ and $\gamma\neq\ominus$, then the guards may be simplified in accordance with Axioms S2, S3, G1, and A6. We define the head normal form this way to facilitate the use of Axiom G7. When a process is in head normal form, one may easily determine its (in)consistency and the conditions for acceptance, as follows.

\begin{restatable}{lemma}{hnfvalue}\label{lem:hnf-value}
    Let $p\neq\bot$ be in HNF, and let $\gamma\in\DD_\ominus$ be its attribute value. Then $p=\ca{\gamma}(p)$ is derivable using equational logic and the axioms of $\TSPac$.    
\end{restatable}

\begin{restatable}{lemma}{hnfaccept}\label{lem:hnf-accept}
    Let $p\neq\bot$ be in HNF. Then $p=NA(p)+\mathbbm{1}[p]\guard\bm{1}$ is derivable using equational logic and the axioms of $\TSPac$.    
\end{restatable}

With these properties established, we now show that each $\TSPac$ process expression can be brought to normal form.

\begin{restatable}{proposition}{hnf}
    Every action-guarded $\TSPac$ process $p$ is derivably equal to some expression in HNF using equational logic and the axioms of $\TSPac$.    
\end{restatable}

The HNF allows us to prove some additional axioms, as well as ground-completeness.

\begin{restatable}{lemma}{distributivity}\label{lem:distributivity}
    The following equations are derivable using the axioms in \Cref{tab:ax-tsps-gen,tab:ax-attr-guard,tab:ax-aux}:
    \begin{align*}
        \delta\rse(x;y) &= (\delta\rse x);y\\
        \delta\guard(x;y) &= (\delta\guard x);y\quad.
    \end{align*}    
\end{restatable}

\begin{restatable}{theorem}{gc}
    Let $p,q$ be recursion-free $\TSPac$ processes such that $p\bisim_{sl}q$. Then $p=q$ is derivable using the axioms in \Cref{tab:ax-tsps-gen,tab:ax-attr-guard,tab:ax-aux}.    
\end{restatable}

\section{Correspondence}\label{sec:correspondence}

We now provide the process-theoretic generalization of the classical correspondence between pushdown automata and context-free grammars. That is, we show that each LTS associated with a pushdown automaton is branching bisimilar to some LTS associated with a $\TSPac$ process, and vice-versa. We cannot use strong bisimilarity because the constructions used require $\tau$-transitions in order to abstract from the semantic differences between the two models. We justify the necessity of these $\tau$-transitions with examples where relevant. To define branching bisimilarity, we use $\twoheadrightarrow$ for the reflexive, transitive closure of $\xrightarrow{\tau}$, and write $p\xrightarrow{(a)}q$ iff $p\xrightarrow{a}q$ or $a=\tau\land p=q$.

\begin{definition}\label{def:branching}
    A \emph{branching bisimulation} is a symmetric relation $\RR\subseteq S\times S$, such that whenever $p\RR q$, then for all $a\in\act$:
    \begin{enumerate}
        \item if $p\xrightarrow{a}p'$ for some $p'\in S$, then there exists $q',q''\in S$ such that $q\twoheadrightarrow q'\xrightarrow{(a)}q''$, $p\RR q'$ and $p'\RR q''$; and
        \item if $p\accept{}$, then there exists $q'\in S$ such that $q\twoheadrightarrow q'$, $p\RR q'$ and $q'\accept{}$.
    \end{enumerate}
    We say $p$ and $q$ are \emph{branching bisimilar} (written $p\bisim_b q$), iff such a relation $\RR$ exists and $p\RR q$.
\end{definition}

Much like the classical correspondence between context-free grammars and pushdown automata, we require a notion of Greibach Normal Form for the process-theoretic correspondence between TSVP processes and PDPs. For a sequence $\alpha\in\PP^*$, we write $\alpha^\dagger$ to denote the process $\bm{1}$ if $\alpha=\epsilon$ and $X;\beta^\dagger$ if $\alpha=X\beta$ for some $\beta\in\PP^*$ and $X\in\PP$. We omit the $\dagger$ superscript when the distinction between the sequence and the associated process expression is clear. Note that by Axiom A8, it is unimportant that for the singleton sequence $X\in\PP$, $X^{\dagger}$ denotes $X;\bm{1}$ rather than the process $X$.

\begin{definition}[Value Passing Greibach Normal Form]
    A process identifier $X$ is in \emph{Value Passing Greibach Normal Form} (VPGNF) iff its defining equation is of the form:
    \[
        X\overeq{def}\sum_{i=1}^{n}\delta_i\guard a_i. \varepsilon_i\rse\alpha_i+\mathbbm{1}\guard\bm{1}
    \]
    with each $\alpha_i$ a sequence of process identifiers in VPGNF, and $\mathbbm{1}\subseteq\DD_\ominus$. We say a recursive specification $\Delta$ is in VPGNF iff each of its identifiers is in VPGNF.
\end{definition}

We note that not every action-guarded specification can be transformed into VPGNF whilst preserving stateless bisimilarity. In fact, we can obtain a specification with a stateless bisimilar initial identifier, where every identifier is in VPGNF, except the initial one. The initial identifier is either of the form $\bot$, or $\gamma\rse X$ with $X$ in VPGNF. Note that $\gamma\rse X$ is strongly bisimilar to some expression in VPGNF, which can be obtained by resolving the guards in $X$. For example:
\[
    d\rse(d\guard a.\bm{0}+\ominus\guard b.\bm{0}) \bisim \ominus\guard a.\bm{0}\quad.
\]
Moreover, $\bot$ is strongly bisimilar to $\bm{0}$, which is in VPGNF. Hence, note that the following proposition uses strong bisimilarity.

\begin{restatable}{proposition}{vpgnfmain}
    For every action-guarded recursive specification $\Delta$ with initial identifier $X_\uparrow$, there exists a recursive specification $\Delta'$ in VPGNF with initial identifier $X_\uparrow'$ such that $X_\uparrow\bisim X_\uparrow'$.    
\end{restatable}

The following lemma yields that each state $p$ of a VPGNF process is bisimilar to some $\gamma\rse\alpha$, where $\gamma\in\DD_\ominus$ and $\alpha\in\PP^+$. The reason we do not describe the exact form of $p$ is because there are many equivalent ways of writing a sequencing, and $p$ can take on any of these forms. For example, the sequencing $X;(Y;Z)$ is bisimilar to $(X;Y);Z$, $X;((\bm{1};Y);Z)$, $\bm{1};(\bm{1};(X;(Y;Z)))$, and so on. Since we do not wish to consider these details, the correspondence proofs use a type of branching bisimulation known as a branching bisimulation up-to strong bisimilarity~\cite{erkens-up-techniques-2020,sangiorgi-enhancements-2011}. We simplify the figures used in examples by merging these states and simply writing $XYZ$.

\begin{restatable}{lemma}{vpgnf}\label{lem:vpgnf}
    Let $\alpha\in\PP^+$ be a non-empty sequence of process identifiers in VPGNF, and let $\gamma\in\DD_\ominus$. If there exists some $a\in\act$ and $\TSPac$ process $p'$ such that $\gamma\rse\alpha\xrightarrow{a}p'$, then there exists $X\in\PP,\alpha',\alpha''\in\PP^*,\beta\in\PP^+$, and $\varepsilon\in\DD_\ominus$ such that:
    \begin{itemize}
        \item $\alpha=\alpha''X\alpha'$,
        \item $Y\accept{\gamma}$ and $Y\nxrightarrow{\gamma,}$ for each identifier $Y$ in $\alpha''$, and
        \item $X\xrightarrow{\gamma,a}\varepsilon\rse\beta$ and $p'\bisim\varepsilon\rse\beta\alpha'$.
    \end{itemize}    
\end{restatable}

We use the following notation, where $x$ is a sequence over an arbitrary domain $X$, and $\alpha$ is a sequence of process identifiers:
\begin{itemize}
    \item $\head{x}$ denotes $\epsilon$ if $x=\epsilon$ and $d$ if $x=dx'$ with $d\in X, x'\in X^*$.
    \item $\tail{x}$ denotes $\epsilon$ if $x=\epsilon$ and $x'$ if $x=dx'$ with $d\in X, x'\in X^*$.
    \item $\mathbbm{1}[\alpha]$ denotes the set $\Set{\gamma\in\DD_\ominus\given\alpha\accept{\gamma}}$, known as the \emph{acceptance condition} of $\alpha$.
\end{itemize}
Since $\mathbbm{1}[\alpha\beta]=\mathbbm{1}[\alpha]\cap\mathbbm{1}[\beta]$ for $\alpha,\beta\in\PP^*$, and the acceptance condition of a process identifier in VPGNF can be determined from its defining equation, one can easily compute the acceptance condition for any sequence of identifiers in VPGNF.

\subsection{Pushdown Processes as TSVP Processes}

In this subsection, we show for a PDA $M=( S,\act,\DD_M,\rightarrow,\uparrow,\downarrow)$, how to construct a $\TSPac$ specification $\Delta$ in VPGNF with initial identifier $I$ such that $\LL(M)\bisim_b I$. By \Cref{def:pdp}, each state of a PDP is of the form $(s,x)$, and by \Cref{lem:vpgnf} each state of the $\TSPac$ process is of the form $\gamma\rse\alpha$. Since $s$ and $\gamma$ are elements of a finite set, and $x$ and $\alpha$ are both sequences, the general idea used in past work is for the constructed specification to satisfy the following properties:
\begin{enumerate}
    \item the set of attributes $\DD$ equals $S$,
    \item there is a process identifier $X_\delta$ for each $\delta\in\DD_M\cup\Set{\epsilon}$,
    \item $s\rse X_{\delta x}\xrightarrow{a}t\rse X_{x'x}$ iff $s\xrightarrow{a[\delta/x']}t$, and
    \item a state $(s,d_1\dots d_n)$ of $\LL(M)$ is branching bisimilar to the state $s\rse X_{d_1}\dots X_{d_n}X_\epsilon$ of the resulting $\TSPac$ process.
\end{enumerate}
There are a few semantics differences between PDPs and VPGNF processes that need to be overcome for this idea to work. The first is about acceptance. By \Cref{def:pdp}, a state $(s,d_1\dots d_n)$ of $\LL(M)$ is accepting iff $s\in{\downarrow}$, whereas by operational rules AA2 and S3, $s\rse X_{d_1}\dots X_{d_n}X_\epsilon$ is accepting iff $s\in\mathbbm{1}[X_{d_1}\dots X_{d_n}X_\epsilon]$. Thus, every process identifier $X\in\PP$ is given a $t\guard\bm{1}$ summand for each $t\in{\downarrow}$. This way, $\mathbbm{1}[X]={\downarrow}$, and consequently $\mathbbm{1}[X_{d_1}\dots X_{d_n}X_\epsilon]={\downarrow}$.

The second difference is with how the transition relations are determined. By \Cref{def:pdp}, the transitions available from $(s,d_1\dots d_n)$ are determined entirely by $s$ and $d_1$. On the other hand, by \Cref{lem:vpgnf}, the transitions of $s\rse X_{d_1}\dots X_{d_n}X_\epsilon$ are determined by the first identifier $X$ in the sequence $X_{d_1}\dots X_{d_n}X_\epsilon$ such that $X\xrightarrow{s,}$ or $X\naccept{s}$. We run into the issue indicated by the following example.

\begin{example}
    Consider the pushdown automaton in \Cref{fig:pda2tsvp}, and note the $t\xrightarrow{a[\epsilon/\epsilon]}u$ transition, which is redundant because when state $t$ is reached, the stack cannot be empty. By the third property listed above, and since the state $t$ has no transitions with $d$ on the top of the stack, it holds that $X_d\nxrightarrow{t,}$. Moreover, since $t$ is accepting, it holds that $X_d\accept{t}$. Therefore, $X_d$ is terminating if assigned attribute $t$, meaning that $t\rse X_dX_\epsilon$ can execute the redundant $t\xrightarrow{a[\epsilon/\epsilon]}u$ transition associated with $X_\epsilon$. This means the resulting TSVP process would not have the same language. Therefore, we cannot relate $t\rse X_dX_\epsilon$ to $(t,d)$.
    \begin{figure}[H]
        \centering
        \begin{tikzpicture}
            \coordinate[] (init);
            \node[node] (s)[right=0.5cm of init] {$s$};
            \node[node, double] (t)[right=of s] {$t$};
            \node[node] (u)[right=of t] {$u$};
            \draw[->] (s) to["${a[\epsilon/d]}$"] (t);
            \draw[->] (t) to["${a[\epsilon/\epsilon]}$"] (u);
            \draw[->] (init) to (s);
        \end{tikzpicture}
        \caption{PDA demonstrating that the $\tau$-transitions in \Cref{def:pda2tsvp} are necessary.}
        \label{fig:pda2tsvp}
    \end{figure}
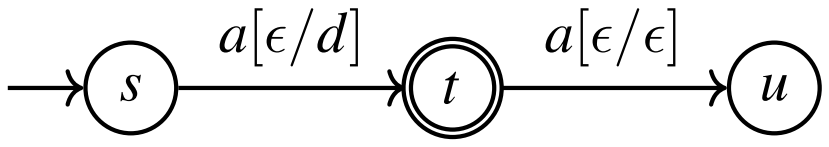
\end{example}

The problem shown by this example is that $s\rse X_{d_1}\dots X_{d_n}X_\epsilon$ can execute a transition that does not stem from $X_{d_1}$, because $X_{d_1}$ may be terminating when assigned attribute $s$. This problem was not noticed in past work. Our construction fixes it by ensuring a $X_\delta\xrightarrow{s,\tau}s\rse X_\delta$ transition for each $\delta\in\DD_M$, meaning that $X_{d_1}$ can never be terminating. The third property listed above no longer holds since we always have $s\rse\alpha\xrightarrow{\tau}s\rse\alpha$. Another consequence is the introduction of divergences. 

We arrive at the construction in the following definition, where we use $\tt$ and $\ff$ for the Booleans true and false. The use of the Booleans here is to ensure that the identifier $X_\epsilon$ only occurs at the very end of a sequencing. Also note that the initial identifier $I$ is defined such that $I$ is in VPGNF, and bisimilar to ${\uparrow}\rse X_\epsilon$.

\begin{definition}\label{def:pda2tsvp}
    Let $M=( S,\act,\DD_M,\rightarrow,\uparrow,\downarrow)$ be some pushdown automaton. The VPGNF specification, $\Delta$, associated with $M$ has $S$ as its attribute set, and the following identifiers $\Set{X_\delta\given\delta\in\DD_M\cup\Set{\epsilon}}\cup\Set{I}$, with $I$ being initial.

    For $x\in\DD_M^*$ and $b\in\mathbbm{B}$, define the sequence of identifiers $\alpha_x^b$ inductively by $\alpha_x^{\tt}=\alpha_x^{\ff}X_\epsilon$, $\alpha_\epsilon^{\ff}=\epsilon$, and $\alpha^{\ff}_{xd}=\alpha^{\ff}_xX_d$. Then, for $\delta\in\DD_M\cup\Set{\epsilon}$, the defining equation of $X_\delta$ has the following summands:
    \begin{itemize}
        \item $s\guard \tau.(s\rse X_\delta)$ for each state $s\in S$ if $\delta\neq\epsilon$,
        \item $s\guard a.(t\rse\alpha_x^{b})$ for each transition $s\xrightarrow{a[\delta/x]}t$ in $M$, where $b=\tt\iff\delta=\epsilon$, and
        \item $s\guard\bm{1}$ for each state $s\in S$ that is final in $M$.
    \end{itemize}
    Lastly, the defining equation for $I$ has a summand $\ominus\guard p$ for each summand ${\uparrow}\guard p$ of $X_\epsilon$.
\end{definition}

\begin{example}\label{eg:pda2tsvp2}
    Consider the following pushdown automaton, $M=(S,\act,\DD_M,\rightarrow,s,\downarrow)$.
    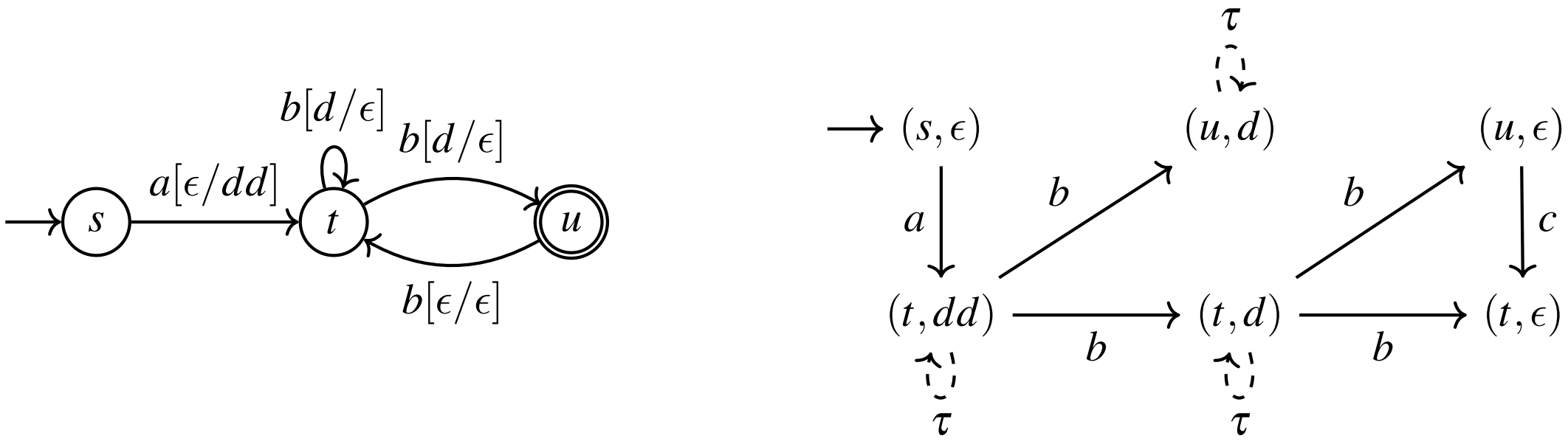
\begin{figure}[H]
        \centering
        \begin{tikzpicture}[node distance=1.5cm]
            \coordinate[] (init);
            \node[node] (s)[right=0.5cm of init] {$s$};
            \node[node] (t)[right=of s] {$t$};
            \node[node, double] (u)[right=of t] {$u$};
            \draw[->] (s) to["${a[\epsilon/dd]}$"] (t);
            \draw[->, loop above] (t) to["${b[d/\epsilon]}$"] (t);
            \draw[->, bend left] (t) to["${b[d/\epsilon]}$"] (u);
            \draw[->, bend left] (u) to["${b[\epsilon/\epsilon]}$"] (t);
            \draw[->] (init) to (s);

            \coordinate[right=3cm of u] (origin);
            \node[] (se)[above=0.5cm of origin] {$(s,\epsilon)$};
            \node[] (tdde)[below=0.5cm of origin] {$(t,dd)$};
            \coordinate[left=0.5cm of se] (init2);
            \node[] (ude)[right=of se] {$(u,d)$};
            \node[] (tde)[right=of tdde] {$(t,d)$};
            \node[] (ue)[right=of ude] {$(u,\epsilon)$};
            \node[] (te)[right=of tde] {$(t,\epsilon)$};

            \draw[->] (se) to["$a$" left] (tdde);
            \draw[->] (tdde) to["$b$"] (ude);
            \draw[->] (tdde) to["$b$" below] (tde);
            \draw[->] (tde) to["$b$"] (ue);
            \draw[->] (tde) to["$b$" below] (te);
            \draw[->] (ue) to["$c$"] (te);
            \draw[->, loop below, dashed] (tdde) to["$\tau$"] (tdde);
            \draw[->, loop below, dashed] (tde) to["$\tau$"] (tde);
            \draw[->, loop above, dashed] (ude) to["$\tau$"] (ude);
            \draw[->] (init2) to (se);
        \end{tikzpicture}
        \caption{Pushdown automaton for \Cref{eg:pda2tsvp2}. The associated pushdown process is on the right, where the accepting states are all those of the form $(s',x)$ with $s'=u$. The dashed $\tau$-transitions are not present in the pushdown process, but are for later reference.}
        \label{fig:pda2tsvp2}
    \end{figure}
    The VPGNF specification associated $M$ is as follows:
    \begin{align*}
        I \aovereq{def}\ominus\guard a.t\rse X_dX_dX_\epsilon\\
        X_{\epsilon} \aovereq{def} s\guard a.t\rse X_dX_dX_\epsilon+u\guard c.t\rse X_\epsilon+u\guard\bm{1}\\
        X_d \aovereq{def}t\guard b.t\rse\epsilon+t\guard b.u\rse\epsilon+\sum_{s'\in S}s'\guard\tau.s'\rse X_d+u\guard\bm{1}
    \end{align*}
    The transition system associated with $I$ can be obtained from the PDP in \Cref{fig:pda2tsvp2} as follows. Firstly, replace every state $(s',x)$ with the corresponding VPGNF state $s'\rse\alpha_{x}^{\tt}$ except for the initial state, which is replaced by $I$. Then, add in the dashed $\tau$-transitions. The $\tau$-transitions stem from the $\sum_{s'\in S}s'\guard\tau.s'\rse X_d$ summation in the defining equation for $X_d$. This is particularly important for the state $u\rse X_dX_\epsilon$, as without this $\tau$-transition, it would hold that $X_d\nxrightarrow{u,}$, which since $X_d\accept{u}$ would allow for a $u\rse X_dX_\epsilon\xrightarrow{c}t\rse X_\epsilon$ transition stemming from $X_\epsilon$.
\end{example}

\begin{restatable}{theorem}{pdatotsvp}
    For every pushdown process, there exists a branching bisimilar action-guarded recursive $\TSPac$ specification.    
\end{restatable}

\subsection{TSVP Processes as Pushdown Processes}

Next, we show for a VPGNF specification with initial identifier $I$ and attribute set $\DD$, how to construct a PDA $M=(S,\act,\DD_M,\rightarrow,\uparrow,\downarrow)$ such that $\LL(M)\bisim_b I$. The idea is like the one we had before, that is, we want:
\begin{itemize}
    \item $S=\DD$,
    \item $\DD_M=\PP$, and
    \item to relate the process $\gamma\rse X_1\dots X_n$ to the state $(\gamma, X_1\dots X_n)$.
\end{itemize}
We need to overcome the same semantic differences as before, namely:
\begin{itemize}
    \item $\gamma\rse X_1\dots X_n$ is accepting iff $\gamma\in\mathbbm{1}[X_1\dots X_n]$, whereas $(\gamma, X_1\dots X_n)$ is accepting iff $\gamma\in{\downarrow}$.
    \item the transitions of $\gamma\rse X_1\dots X_n$ are determined by the first identifier $X_i$ in $X_1\dots X_n$ such that $X_i\xrightarrow{\gamma,}$ or $X_i\naccept{\gamma}$, whereas the transitions of $(\gamma, X_1\dots X_n)$ are determined by $\gamma$ and $X_1$.
\end{itemize}
We first consider the difference in the transition relations. A classical approach, and one that can be used in the absence of attributes~\cite{baeten-pushdown-2023}, is to convert the specification to an `acceptance-irredundant' form, which would eliminate terminating identifiers from $X_1\dots X_n$. This way, the first non-terminating identifier in $X_1\dots X_n$ is $X_1$, which is what we want. It was believed such an approach would work in the presence of attributes as well~\cite{baeten-pushdown-2023,baeten-sequential-2024}, we argue otherwise using the following example.

\begin{example}
    Consider the TSVP specification in \Cref{fig:tsvp2pda}. Note that the process $Z$ is terminating when no attribute is assigned, and therefore the process $ZX$ may execute the $a$-transition originating from $X$. This cannot directly be mimicked by a PDP, since $Z$ is above $X$ on the stack. The acceptance-irredundance approach would not allow for a terminating identifier to be placed between two non-terminating identifiers. We cannot do the same since whether or not $Z$ is terminating depends on the attribute value assigned to it, and this attribute value cannot be known \emph{a priori} when placing $Z$ on the stack. In particular, the process $X$ transitions to the state $YZX$. The attribute value assigned to $ZX$ in the next state is then determined by $Y$, and not by $X$.    
    
    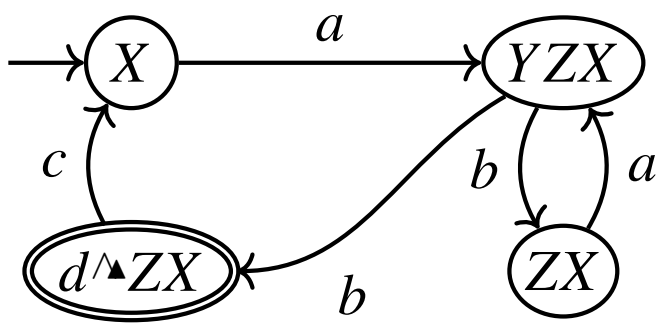
\begin{figure}[H]
        \centering
        \begin{tikzpicture}
            \node[] (aligned) {$\begin{aligned}
                X \aovereq{def} a.YZX + d\guard\bm{1}\\
                Y \aovereq{def} b.\bm{1} + b.(d\rse\bm{1})\\
                Z \aovereq{def} \bm{1} + d\guard c.\bm{1}                
            \end{aligned}$};
            \node[] (origin) at (aligned)[xshift=5cm] {};
            \node[node] (X)[above left=0.5cm of origin] {$X$};
            \node[node, ellipse] (YZX)[right=2cm of X] {$YZX$};
            \node[node, ellipse] (ZX)[below=0.75cm of YZX] {$ZX$};
            \node[node, ellipse, double] (dZX)[below=0.75cm of X] {$d\rse ZX$};
            \coordinate[left=0.5cm of X] (init);

            \draw[->] (init) to (X);
            \draw[->] (X) to["$a$"] (YZX);
            \draw[->, bend left] (dZX) to["$c$"] (X);
            \draw[->, in=0, out=210] (YZX) to["$b$" near end] (dZX);
            \draw[->, bend right] (YZX) to["$b$" left] (ZX);
            \draw[->, bend right] (ZX) to["$a$" right] (YZX);
        \end{tikzpicture}
        \caption{TSVP specification and its LTS, demonstrating the necessity of the $\tau$-transitions in our constructions.}
        \label{fig:tsvp2pda}
    \end{figure}
\end{example}

Since we cannot use acceptance-irredundance, our construction uses a $s\xrightarrow{\tau[d/\epsilon]}s$ transition whenever the process identifier associated with $d$ is terminating upon assignment of the attribute associated with $s$. This essentially emulates sequential value passing.

Next, we consider the differences in acceptance. In the absence of attributes, one can use a special type of GNF such that if $\alpha\xrightarrow{a}p'$, then whether or not $p'\accept{}$ can be determined entirely from information given by $\head{\alpha}$~\cite{baeten-pushdown-2023}. As with the previous example, this is no longer applicable since acceptance depends on an attribute value that cannot be known \emph{a priori}. We need to store some additional information on the stack.

Due to the $s\xrightarrow{\tau[d/\epsilon]}s$ transitions that are used to pop terminating identifiers from the stack, we may restrict our attention to processes of the form $\gamma\rse\alpha$ with $\alpha=X_1\dots X_n$ and $\gamma\rse X_1$ non-terminating. \Cref{lem:vpgnf} tells us that if $\gamma\rse\alpha\xrightarrow{a}p'$, then $p'$ is of the form $\varepsilon\rse\beta\tail{\alpha}$, where $\varepsilon$ and $\beta$ are determined by $X_1$. Then, since:
\begin{itemize}
    \item $p'\accept{}$ iff $\varepsilon\in\mathbbm{1}[\beta\tail{\alpha}]$,
    \item $\varepsilon\in\mathbbm{1}[\beta\tail{\alpha}]$ iff $\varepsilon\in\mathbbm{1}[\beta]\cap\mathbbm{1}[\tail{\alpha}]$, and
    \item $\varepsilon$ and $\beta$ are determined by $X_1$,
\end{itemize}
a PDA can determine whether or not $p'\accept{}$ by storing $\mathbbm{1}[\tail{\alpha}]$ alongside $X_1$ on the stack. Thus, the state $\gamma\rse\alpha$ of a TSVP process with $\alpha=X_1\dots X_n$ will relate to $(\gamma,\overline{\alpha})$ with $\overline{\alpha}=( X_1,\mathbbm{1}[X_2\dots X_n])\dots( X_n,\mathbbm{1}[\epsilon])$. To maintain this structure, define for $\alpha\in\PP^*$ and $\mathbbm{1}\subseteq\DD_\ominus$, the sequence $\overline{\alpha}^\mathbbm{1}\in (\PP\times2^{\DD_\ominus})^*$ as:
\[
\overline{\alpha}^{\mathbbm{1}}=
\begin{cases}
    \epsilon&\text{if }\alpha=\epsilon\\
    \overline{\beta}^{\mathbbm{1}[X]\cap\mathbbm{1}}( X, \mathbbm{1}[X]\cap\mathbbm{1})&\text{if }\alpha=\beta X\text{ for some }\beta\in\PP^*,X\in\PP
\end{cases}
\]
and note the following properties:
\begin{enumerate}
    \item $\overline{\alpha}^{\DD_\ominus}=\overline{\alpha}$,
    \item $\tail{\overline{\alpha}}=\overline{\tail{\alpha}}$, and
    \item $\overline{\alpha}^{\mathbbm{1}[\beta]}\overline{\beta}=\overline{\alpha\beta}$.
\end{enumerate}

We arrive at the construction in the following definition. The constructed PDA has $(\mathbbm{B}\times\DD_\ominus)\cup\Set{{\uparrow}}$ as its set of states rather than $\DD_\ominus$. The Boolean is used to determine the set of accepting states, which is the set of states where this Boolean equals $\tt$. The state $\uparrow$ is initial, and is used to prepare the stack.

\begin{definition}\label{def:tsvp2pda}
    Let $\Delta$ be some $\TSPac$ specification in VPGNF with initial identifier $I$. The PDA associated with $\Delta$ is defined as $M=( S,\act,\DD_M,\rightarrow, {\uparrow},\downarrow)$ where:    
    \begin{itemize}
        \item $S=(\mathbbm{B}\times\DD_\ominus)\cup\Set{{\uparrow}}$,
        \item $\DD_M=\PP\times2^{\DD_\ominus}$,
        \item $\rightarrow$ is the least relation such that:
        \begin{itemize}
            \item $( b,\gamma)\xrightarrow{a[( X, \mathbbm{1})/\overline{\alpha}^\mathbbm{1}]}( b',\varepsilon)$ for each summand $\delta\guard a.\varepsilon\rse\alpha$ of $X$ with $\delta\preccurlyeq\gamma$, where $b'=\tt\iff\varepsilon\in\mathbbm{1}[\alpha]\cap\mathbbm{1}$,
            \item $( b,\gamma)\xrightarrow{\tau[( X,\mathbbm{1})/\epsilon]}( b,\gamma)$ iff $\gamma\in\mathbbm{1}[X]$ and there is no summand $\delta\guard a.\varepsilon\rse\alpha$ of $X$ with $\delta\preccurlyeq\gamma$, and
            \item ${\uparrow}\xrightarrow{\tau[\epsilon/\overline{I}]}( b,\ominus)$, where $b=\tt\iff\ominus\in\mathbbm{1}[I]$.
        \end{itemize}
        \item $\downarrow$ is the least set such that $\Set{\tt}\times\DD_\ominus\subseteq\accept{}$, and $I\accept{}$ implies ${\uparrow}\in\accept{}$.       
    \end{itemize}
\end{definition}

\begin{example}\label{eg:tsvp2pda2}
    Consider the VPGNF specification below.
    \begin{align*}
        X \aovereq{def} \ominus\guard a.YZ+\ominus\guard\bm{1}\\
        Y \aovereq{def} \ominus\guard b.d\rse Z+\ominus\guard c.Z\\
        Z \aovereq{def} \sum_{\delta\in\DD_\ominus}\delta\guard\bm{1}  
    \end{align*}
    The LTS associated with $X$ is given on the left of \Cref{fig:tsvp2pda2}. The pushdown automaton $M$ associated with $X$, as given by \Cref{def:tsvp2pda} is rather large and difficult to interpret. Thus, we provide the PDP $\LL(M)$ instead on the right of \Cref{fig:tsvp2pda2}.

    Recall that the construction in \Cref{def:tsvp2pda} uses $\tau$-transitions to pop a terminating identifier off the stack. This is visible from the fact that states of the form $(s, \overline{Z\alpha})$ always have a $\tau$-transition to $(s,\overline{\alpha})$, since the identifier $Z$ is unconditionally terminating.

    Our construction pushes sequences of the form $\overline{\alpha}^{\mathbbm{1}}$ onto the stack. This is done such that the stack contents is always of the form $\overline{\beta}$. This information is used by the PDA to determine the accepting states: note that the only states reachable from $(\uparrow,\epsilon)$ are of the form $((b,\delta), \overline{\alpha})$ where $b=\tt$ iff $\delta\in\mathbbm{1}[\alpha]$.
    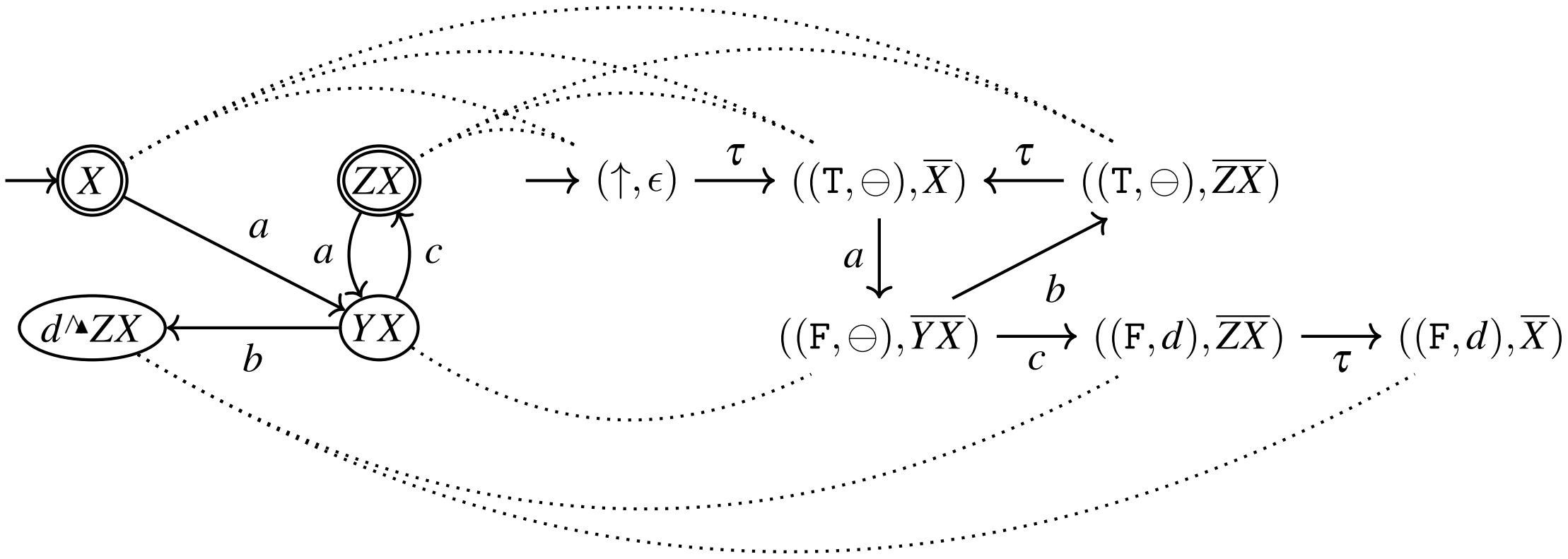
\begin{figure}[H]
        \centering
        \begin{tikzpicture}[node distance=0.75cm]
            \node[node, double] (X) {$X$};
            \node[node, ellipse, double] (ZX)[right=2cm of X] {$ZX$};
            \node[node, ellipse] (YX)[below=0.75cm of ZX] {$YX$};
            \node[node, ellipse] (dZX)[below=0.75cm of X] {$d\rse ZX$};
            \coordinate[left=0.5cm of X] (init);

            \draw[->] (init) to (X);
            \draw[->] (X) to["$a$"] (YX);
            \draw[->, bend right] (ZX) to["$a$" left] (YX);
            \draw[->, bend right] (YX) to["$c$" right] (ZX);
            \draw[->] (YX) to["$b$"] (dZX);
            
            \coordinate[right=1cm of ZX] (pinit);
            \node (uparrow)[right=0.5cm of pinit] {$(\uparrow,\epsilon)$};
            \node (pX)[right=of uparrow] {$((\tt,\ominus), \overline{X})$};
            \node (pZX)[right=of pX] {$((\tt,\ominus), \overline{ZX})$};
            \node (pYX)[below=of pX] {$((\ff,\ominus), \overline{YX})$};
            \node (pdZX)[right=of pYX] {$((\ff,d), \overline{ZX})$};
            \node (pdX)[right=of pdZX] {$((\ff,d), \overline{X})$};

            \draw[->] (pinit) to (uparrow);
            \draw[->] (uparrow) to["$\tau$"] (pX);
            \draw[->] (pZX) to["$\tau$" above] (pX);
            \draw[->] (pX) to["$a$" left] (pYX);
            \draw[->] (pYX) to["$c$" below] (pdZX);
            \draw[->] (pdZX) to["$\tau$" below] (pdX);
            \draw[->] (pYX) to["$b$" below right] (pZX);

            \draw[dotted, bend left] (X) to (uparrow);
            \draw[dotted, bend left] (X) to (pX);
            \draw[dotted, bend left] (X) to (pZX);
            \draw[dotted, bend right] (dZX) to (pdZX);
            \draw[dotted, bend right] (dZX) to (pdX);
            \draw[dotted, bend left] (ZX) to (uparrow);
            \draw[dotted, bend left] (ZX) to (pX);
            \draw[dotted, bend left] (ZX) to (pZX);
            \draw[dotted, bend right] (YX) to (pYX);
        \end{tikzpicture}
        \caption{On the left is the LTS associated with the VPGNF specification in \Cref{eg:tsvp2pda2}. On the right is the PDP associated with this specification, as described by \Cref{def:tsvp2pda}. The accepting states of this PDP are not indicated here, they are the states $(s,x)$ for which $s={\uparrow}$ or $s=(\tt,\delta)$ for some $\delta\in\DD_\ominus$. The dotted lines indicate a branching bisimulation, the pairs of which are all $(p,q)$ such that $p\,\raisebox{2pt}{\dots} q$.}
        \label{fig:tsvp2pda2}
    \end{figure}
\end{example}

\begin{restatable}{theorem}{tsvptopda}
    For every action-guarded recursive $\TSPac$ specification, there exists a branching bisimilar pushdown process.    
\end{restatable}

\section{Conclusion}\label{sec:conclusion}

We investigated the problem of a process-theoretic counterpart to the classical correspondence between pushdown automata and context-free grammars, which was previously considered solved~\cite{baeten-pushdown-2023,baeten-sequential-2024}. We found some errors in the constructions used, suggesting that a strong bisimilarity correspondence cannot be established. 

Before correcting these errors, we first established an alternative semantics for sequential value passing, following previous ideas~\cite{baeten-sequential-2024}. These semantics are less involved, using fewer operational rules than either of the previous theories. The operational rules can also be obtained from the rules for $\TSPs$ in a straightforward manner. The resulting semantics has desirable properties, such as the associativity of sequencing, which was not sound in the previous variant of sequential value passing~\cite{baeten-sequential-2024,costa-martins-axiomatising-2025}. The key to these semantics is that there are only two rules for deriving the structure of the $\TSPac$ transition system space, and that all other operational rules are only for deriving conditional behaviour or consistency.

We then establish a branching bisimilarity correspondence between pushdown processes and recursive $\TSPac$ processes. The $\tau$-transitions used in our constructions show how a stack can emulate a sequencing by popping terminating identifiers off the stack, and how a sequencing can emulate a stack by introducing divergences that prevent the head of the sequencing from terminating.\smallskip

\noindent\textit{Future Work.} Seeing branching bisimilarity appear in the correspondence theorem raises the question of what sort of properties $\TSPac$ processes have in branching bisimulation semantics. We are curious about a (stateless) branching bisimilarity equational theory for $\TSPac$, and if there are similar decidability results for $\TSPac$ as for context-free processes~\cite{huttel-silence-1992,caucal-branching-1992}, a class of processes closely related to $\TSPac$~\cite{contextfree}.

Alternatively, one could revisit strong bisimilarity, since we were not able to formally prove that $\TSPac$ processes and pushdown processes have different expressive power in strong bisimulation semantics, raising the question of whether or not this really is the case. Perhaps, a strong bisimilarity correspondence could be established by restricting the scope to certain classes of PDPs and $\TSPac$ processes. For example, there is the notion of a \emph{normed} pushdown automata~\cite{stirling-decidability-1998}, a class of pushdown automata which can always execute an action when the stack is non-empty. Notably, the pushdown automaton in \Cref{fig:pda2tsvp2}---used to justify the $\tau$-transitions in the construction from PDPs to $\TSPac$ processes---is not a normed pushdown automaton.

\nocite{*}
\bibliographystyle{eptcs}
\bibliography{bib}




\end{document}